\documentclass{article}

\PassOptionsToPackage{numbers,sort&compress}{natbib}
\usepackage[preprint]{neurips_2026}
\makeatletter
\renewcommand{\@noticestring}{\phantom{Preprint.}}
\makeatother
\usepackage[utf8]{inputenc}
\usepackage[T1]{fontenc}

\ifdefined\pdfinfoomitdate
\fi
\ifdefined\pdfsuppressptexinfo
\fi

\usepackage{xurl}
\usepackage{graphicx}
\usepackage[caption=false,font=footnotesize]{subfig}
\usepackage{booktabs}
\usepackage[table]{xcolor}
\usepackage{array}
\usepackage{multirow}

\usepackage{tabularx}
\usepackage{amssymb}
\usepackage{microtype}
\usepackage[hidelinks]{hyperref}
\newcommand{\ourbench}{PABench}

\newcommand{\kkk}{K}
\newcommand{\ddd}{D}
\newcommand{\rrr}{R}
\newcommand{\pz}{\texttt{P-0}}
\newcommand{\phint}{\texttt{P-Hint}}
\newcommand{\tz}{\texttt{T-0}}
\newcommand{\thint}{\texttt{T-Hint}}

\newcommand{\myparagraph}[1]{\paragraph{#1}}

\title{Benchmarking Large Language Models on Parallel Algorithmic Reasoning}
\author{%
  \makebox[0.42\textwidth][c]{Xiangyun Ding} \\
  University of California, Riverside \\
  \texttt{xding047@ucr.edu}
  \And
  \makebox[0.42\textwidth][c]{Letong Wang} \\
  DePaul University \\
  \texttt{lwang107@depaul.edu}
  \AND
  \makebox[0.42\textwidth][c]{Ziyang Men} \\
  University of California, Riverside \\
  \texttt{ziyang.men@email.ucr.edu}
  \And
  \makebox[0.42\textwidth][c]{Yan Gu} \\
  University of California, Riverside \\
  \texttt{ygu@cs.ucr.edu}
  \AND
  \makebox[0.42\textwidth][c]{Yihan Sun} \\
  University of California, Riverside \\
  \texttt{yihans@cs.ucr.edu}
}

\begin{document}

\maketitle

\begin{abstract}
Large language models are now widely-adopted in code generation, 
yet modern performance-critical applications demand programs that are both correct and fast, 
which increasingly relies on utilizing parallelism. 
Writing efficient parallel code is not simply a syntactic transformation; 
it demands specialized knowledge distinct from sequential paradigms, 
and deep algorithmic reasoning to optimize performance.
Whether models can design such algorithms and match
the performance of implementations by human experts remains an open problem.
We present \ourbench{}, a benchmark for evaluating model-generated code on parallel algorithm design
and implementation. It contains 50 carefully-designed problems, ranging from fundamental parallel
primitives to tasks requiring nontrivial algorithmic reasoning. 
We categorize the problems based on their inherent difficulty, 
knowledge availability, and reasoning depth, to unlock fine-grained analysis on model performance. 
Each problem
provides correctness tests and performance inputs. Generated code is compared
with sequential and parallel reference implementations written by human
experts. 
The benchmark tests code generation from problem statements
and parallelization of sequential reference code, each with and without
algorithmic hints. 

We evaluate five models under one sequential and four parallel settings,
producing 1,250 programs. Of the 1,000 parallel programs evaluated with 192
workers, 669 pass all correctness checks and complete within the time limit. 
Among these, 644 run faster than the sequential reference, but only 145
outperform the parallel reference. 
These results show that models often produce code that beats sequential baselines, but matching expert parallel implementations remains difficult. 
In addition, we analyze the models' performance based on different difficulty-knowledge-reasoning level combinations,
evaluate the impact of hints and sequential references, 
and highlight qualitative case studies on typical model behaviors.

\end{abstract}

\section{Introduction}

Large language models (LLMs) have rapidly become part of everyday software development. 
To support this trend, models have been increasingly pre-trained and fine-tuned specifically for code \cite{roziere2023code,guo2024deepseek,hui2024qwen2}, as well as for targeted domain applications \cite{thakur2024verigen,chen2026parcoder,nichols2024hpc,yang2026parevo}. 
Driven by these rapid advances, an extensive suite of benchmarks has emerged---often framed as ``Can LLMs do X?''---to evaluate coding capability of LLMs, 
ranging from unit-level code generation \cite{chen2021evaluating,austin2021program,liu2023your}
to complex repository-scale engineering \cite{jimenez2024swe,yang2024swe,huang2026deepswe},
and competitive programming \cite{jain2025livecodebench,xu2026beyond}.
Through these collective efforts, that LLMs \emph{can} write code is arguably widely recognized.
The questions that now matter are how good their code is, and to what extent it can replace code written by human experts.

Many of the programs that developers write, and those they ask LLMs to write, must be not only correct but also fast (and often, the faster the better). 
On modern hardware, high performance almost always requires parallelism. 
Yet, writing efficient parallel code remains notoriously difficult for human programmers. 
This in turn makes the prospect of LLM-assisted parallel programming appealing. 

Realizing this potential, however, is not straightforward. 
Once speed becomes a requirement, programming is no longer a purely engineering task. 
Writing correct code may amount to carrying out a well-specified task, 
but fast code demands algorithm design and reasoning. 
In the sequential setting, the algorithm-design ability of LLMs has been studied extensively. 
General-purpose models can already solve complex algorithmic problems, 
and specialized models reach gold-medal-level performance on International Olympiad in Informatics tasks~\cite{el2025competitive,ficek2026post}. 
Whether this ability carries over to the parallel setting is unclear. 
Parallel programming demands deep hardware awareness, faces severe data scarcity in pre-training corpora, and often requires fundamentally distinct algorithmic paradigms from sequential algorithms. 
Many problems with simple textbook sequential solutions, such as longest increasing subsequence (LIS) and strongly connected component (SCC), 
have efficient parallel algorithms that took the research community years to discover. 
Writing good parallel code thus requires designing a correct algorithm, analyzing complexity, optimizing efficiency, understanding hardware constraints, etc. 
A comprehensive benchmark should ideally evaluate the performance of model-generated code across all these dimensions. 

Despite the abundance of LLM benchmarks in other domains, relatively little work has addressed the topic of evaluating the parallel performance. 
Pioneering benchmarks targeting parallel programming~\cite{nichols2024can,chen2025pcebench} have laid crucial foundations by primarily focusing on functional correctness and thread safety (such as avoiding data races), 
often measuring performance as speedup over a sequential baseline. 
Furthermore, task sets in existing benchmarks tend to fall into two main categories:
classic or straightforward tasks with well-known parallel solutions (e.g., sorting, matrix-multiplication, etc.)~\cite{nichols2024can,jhaveri2026parbench,li2026codegenbench,ouyang2025kernelbench,davis2025pareval}, 
or problems borrowed from sequential competitive programming~\cite{chen2025pcebench} whose inherent parallelizability is less characterized. 
As a result, existing evaluations provide valuable insights into \emph{whether models know how to parallelize code}, 
but leave open the question of \emph{how effectively they can maximize actual parallel performance}\footnote{We review existing benchmarks in more detail in Section \ref{sec:related}.}.

In this paper, we present \emph{\textbf{Parallel Algorithm Benchmark (\ourbench{})}}, a benchmark for evaluating the ability of LLMs to design parallel algorithms and write high-performance parallel code. 
\ourbench{} currently consists of 50 problems, ranging from fundamental parallel primitives such as scan and sorting to problem-solving tasks that require nontrivial algorithm design, 
mostly selected from university parallel algorithms courses and active research questions from recent papers. 
We carefully select and design all problems to ensure that most of them exhibit substantial inherent parallelism, in the sense that they admit established parallel solutions that significantly outperform sequential baselines.  
This does not mean that parallelizing them is easy. For many problems, the parallel solution follows an approach entirely different from the sequential one, and for some, how to parallelize them efficiently remains an open research question. 

To systematically evaluate LLM capabilities across diverse challenges and realistic workflows, \ourbench{} introduces both a multi-dimensional problem taxonomy and multiple evaluation settings. 
We characterize the problems along three axes: parallel difficulty (whether theoretically-efficient parallel solutions exist), algorithmic knowledge (how extensively the problem is documented in the literature), and reasoning requirements (whether it requires direct pattern retrieval or algorithmic reduction). 
Furthermore, to reflect different degrees of developer assistance, we evaluate models under four parallel settings:
problem statement only (\pz{}), statement with human-crafted hints (\phint{}), statement with sequential reference code (\tz{}), 
and both hints and reference code (\thint{}).
Analyzing model performance across problem categories and settings reveals many interesting findings, which we show in Section \ref{sec:results}.

We compare LLM-generated code against human-written implementations, drawn either from state-of-the-art open-source libraries or from our own implementations. 
Overall, while LLM-generated code routinely outperforms sequential baselines (in 644/1,000 cases), it rarely outperforms human-written parallel implementations (only 145/1,000 cases).
Across the five models and four parallel settings, the LLM-generated code has a geometric-mean runtime 2.13-10.19 times \emph{slower} than human-written parallel code.
Models excel primarily on classic problems such as merging and dense matrix multiplication, reaching up to 2.55$\times$ and 6.43$\times$ over human-written parallel references, respectively.
In general, providing algorithmic hints and sequential reference code improves both functional correctness (pass rate) and runtime efficiency, but they can also negatively impact the results. 
Finally, across problem taxonomy, knowledge availability exhibits high correlation with performance. 
Reasoning depth introduces an asymmetric effect: while it poses little difficulty on inherently simple tasks, it severely affects model performance on complex (higher difficulty) or poorly-documented problems (lower knowledge availability).

To support long-term maintainability, \ourbench{} is designed to be easily extensible to new models and workloads.
We will make our benchmark suite and evaluation pipeline publicly available and welcome continuous contributions from the community.

\section{Benchmark Design}
\label{sec:benchmark-design}

\ourbench{} evaluates whether LLMs can design and implement correct and
efficient parallel algorithms across 50 problems. We first introduce the
problem suite and its knowledge, difficulty, and reasoning categories.
We then describe how models generate code under different prompt settings,
followed by the procedure for checking correctness, measuring runtime, and
computing speedup over sequential and parallel reference implementations.

\subsection{Problem Suite}
\label{sec:problem-suite}

We curate 50 problems from parallel algorithms courses, applications in
open-source parallel libraries, research papers, and online judges. These
sources contribute foundational algorithm exercises, concrete applications,
advanced parallel methods, and problems requiring algorithmic modeling.
The suite spans sequence processing, sorting, graph algorithms, dynamic
programming, trees and spatial indexes, computational geometry, and numerical
computation. We categorize the problems along three dimensions: algorithmic
knowledge (\kkk{}), parallel difficulty (\ddd{}), and reasoning requirements (\rrr{}).
Source and application domain provide additional context.
Table~\ref{tab:problems} lists all 50 problems and their \kkk{}, \ddd{}, and \rrr{} labels.

\myparagraph{Algorithmic knowledge (\kkk{}).}
This dimension describes the
algorithmic knowledge and existing implementations available for a problem.
K1 covers algorithms commonly taught in entry-level parallel algorithms/programming courses. 
K2 covers algorithms from the research literature with publicly available
implementations. K3 covers problems for which little or no existing parallel
code is available. %
These categories aim to examine how models perform on familiar algorithms, 
research algorithms with existing code, and problems with few implementation examples.

\myparagraph{Parallel difficulty (\ddd{}).}
This dimension concerns the
parallel algorithms and complexity bounds known for a problem. We distinguish
three cases: D1 covers problems with theoretically-efficient solutions, 
namely with known work-efficient algorithms and polylogarithmic span; 
D2 covers problems with known non-trivial parallel algorithms whose guarantees involve additional
work or longer, possibly input-dependent span; 
and D3 covers problems for which an effective parallel algorithm is not known under the stated assumptions.
Here work efficiency means that total work (number of operations) matches the asymptotic cost of the
best-known sequential algorithm, while span measures the longest dependency chain. 
We assign these labels based on the work and span of the best known parallel
algorithms in the literature. 

\myparagraph{Reasoning requirements (\rrr{}).}
This dimension describes the
reasoning needed to turn a problem statement into an algorithm. We distinguish
two categories: \textbf{a} covers tasks that directly ask for an established
computation, while \textbf{b} requires an additional modeling or algorithm-design
step. %

\begin{table}[tbp]
\centering
\small
\setlength{\tabcolsep}{3pt}
\caption{\normalfont{The 50 benchmark problems. \kkk{}, \ddd{} and \rrr{} are the knowledge, difficulty and reasoning labels
(\kkk{}, \ddd{}: 1 = easiest, 3 = hardest; \rrr{}: a = simpler, b = harder). Category: Graph; DS = data structure; Geom. = geometry;
DP = dynamic programming; Sequence; Other. GLWS = Generalized Least Weight Subsequence~\cite{GALIL199249}. OAT = Optimal Alphabetic Tree~\cite{doi:10.1137/0121057}.}}
\label{tab:problems}
\begin{tabular}{@{}llccc l@{}}
\toprule
Code & Problem & \kkk{} & \ddd{} & \rrr{} & Category \\
\midrule
\textsf{CC} & Connected Components (Flooding) & 1 & 1 & a & Graph \\
\textsf{MatMul} & Dense Matrix Multiplication & 1 & 1 & a & Other \\
\textsf{FFT} & Fast Fourier Transform & 1 & 1 & a & Other \\
\textsf{Histogram} & Histogram & 1 & 1 & a & Sequence \\
\textsf{MIS} & Maximal Independent Set & 1 & 1 & a & Graph \\
\textsf{Concat} & Concatenate & 1 & 1 & a & Sequence \\
\textsf{MSF} & Minimum Spanning Forest & 1 & 1 & a & Graph \\
\textsf{IntSort} & Integer Sorting & 1 & 1 & a & Sequence \\
\textsf{Merge} & Merging & 1 & 1 & a & Sequence \\
\textsf{Scan} & Prefix Sum (Scan) & 1 & 1 & a & Sequence \\
\textsf{RotR} & Rotate Array Right (Cyclic Shift) & 1 & 1 & a & Sequence \\
\textsf{RowSum} & Row Sum from CSR Offsets & 1 & 1 & a & Sequence \\
\textsf{Spiral} & Spiral Matrix & 1 & 1 & a & Other \\
\textsf{Parens} & Balanced Parentheses (Scan Variant) & 1 & 1 & b & Sequence \\
\textsf{Fib} & Fibonacci Sequence (Scan Variant) & 1 & 1 & b & Sequence \\
\textsf{MaxSubarr} & Maximum Subarray Sum & 1 & 1 & b & Sequence \\
\textsf{Stock} & Purchasing Stock (Scan Variant) & 1 & 1 & b & Sequence \\
\textsf{SunnyDay} & Sunny Day (Scan Variant) & 1 & 1 & b & Sequence \\
\textsf{BFS} & Breadth-First Search & 1 & 2 & a & Graph \\
\textsf{SCC} & Strongly Connected Components & 1 & 2 & a & Graph \\
\textsf{Schedule} & Program Schedule (BFS Variant) & 1 & 2 & b & Graph \\
\midrule
\textsf{Hull} & Convex Hull & 2 & 1 & a & Geom. \\
\textsf{Delaunay} & Delaunay Triangulation & 2 & 1 & a & Geom. \\
\textsf{LDD} & Low-Diameter Decomposition & 2 & 1 & a & Graph \\
\textsf{Huffman} & Huffman Tree & 2 & 1 & a & Other \\
\textsf{Shuffle} & Knuth Shuffle & 2 & 1 & a & Sequence \\
\textsf{Primes} & Primes up to n & 2 & 1 & a & Other \\
\textsf{RangeRep} & Range Report Query & 2 & 1 & a & DS, Geom. \\
\textsf{SA} & Suffix Array & 2 & 1 & a & DS \\
\textsf{TriCount} & Triangle Counting & 2 & 1 & a & Graph \\
\textsf{2D-LP} & 2D Linear Programming & 2 & 1 & a & Geom. \\
\textsf{SlideMax} & Sliding Window Maximum & 2 & 1 & b & Sequence \\
\textsf{SubtreeSum} & Subtree Total & 2 & 1 & b & DS \\
\textsf{StuAge} & Student Age (BFS Variant) & 2 & 1 & b & Graph \\
\textsf{BC} & Betweenness Centrality & 2 & 2 & a & Graph \\
\textsf{C4.5} & Decision Tree (C4.5) & 2 & 2 & a & DS \\
\textsf{EditDist} & Edit Distance & 2 & 2 & a & DP \\
\textsf{k-Core} & k-Core Decomposition & 2 & 2 & a & Graph \\
\textsf{kNN} & k-Nearest Neighbors & 2 & 2 & a & DS, Geom. \\
\textsf{LIS} & Longest Increasing Subsequence & 2 & 2 & a & DP \\
\textsf{SetCover} & Set Cover & 2 & 2 & b & Graph \\
\midrule
\textsf{CartTree} & Cartesian Tree & 3 & 1 & a & DP \\
\textsf{RectArea} & Rectangle Total Area & 3 & 1 & b & DS, Geom. \\
\textsf{Brackets2} & Two-Type Bracket Matching & 3 & 1 & b & Other \\
\textsf{ActSel} & Weighted Activity Selection & 3 & 2 & a & DP \\
\textsf{PostOffice} & Convex Post Office (GLWS variant) & 3 & 2 & b & DP \\
\textsf{StoneMerge} & Stone Merging (OAT variant) & 3 & 2 & b & DP \\
\textsf{Josephus} & Josephus Problem & 3 & 3 & a & Other \\
\textsf{MaxFlow} & Push-Relabel Max Flow & 3 & 3 & a & Graph \\
\textsf{Knapsack} & 0/1 Knapsack & 3 & 3 & a & DP \\
\bottomrule
\end{tabular}
\end{table}

\myparagraph{Problem Specification.} Each problem includes the following components:
\begin{enumerate}
  \item \textbf{Problem statement.} A statement specifying the
  task, constraints, and output requirements.
  \item \textbf{Example input/output.} Sample inputs and their expected outputs.
  \item \textbf{C++ interface.} The benchmark defines the \texttt{Input} and
  \texttt{Output} types. The model must implement \texttt{Solve} with the provided
  signature, reading the input and writing its result to the output parameter.
  \item \textbf{Hint.} A suggested algorithmic approach, provided to the model
  only in \texttt{Hint} settings.
  \item \textbf{Test cases.} Inputs for checking correctness and measuring
  performance.
  \item \textbf{Reference solutions.} Sequential and parallel implementations
  used as baselines.
\end{enumerate}

Table~\ref{tab:examples} showcases representative problems for each category, detailing their statements and algorithmic hints. 
These hints describe the exact algorithms used in human-written parallel solutions. 
Crucially, the problems were categorized independently of (and prior to evaluating) the performance of LLM-generated or human-written code.
For individual tasks, classifications can occasionally sit on the boundary between two levels. 
As such, the evaluation results are most informative when analyzed as aggregate category-level statistics rather than fine-grained individual labels.

\myparagraph{Example Problems.} We list some problems with their statements in Table~\ref{tab:examples} to illustrate the \ourbench{} problem set and discuss some of the examples here. 
\texttt{Merge} and \texttt{BFS} are classic problems. 
\texttt{Merge} has a known work-efficient and polylogarithmic-span algorithm, categorized in D1.
Practical \texttt{BFS} algorithms usually have span proportional to the graph diameter, which can benefit from non-trivial parallelism, and thus are categorized as D2. Both of them belong to K1 (basic knowledge) and Ra (no reasoning). 
\texttt{StuAge} is a problem formulated in a real-world scenario, but can be solved by a variant of parallel BFS. 
Therefore, it also belongs to K1 and D2 as BFS does, but has Rb due to the additional reasoning requirement. 
\texttt{Shuffle} asks to simulate the Knuth shuffle algorithm, which has a known parallel algorithm in~\cite{shun2015sequential} and is later studied in various papers~\cite{blelloch2020optimal,gu2021parallel}. We categorize it as K2$\cdot$D1$\cdot$Ra. 
Finally, \texttt{Josephus} (K3$\cdot$D3$\cdot$Ra) is a classic problem with a well-known sequential solution, but little is known about its parallel variant.

\begin{table}[p]
\centering
\footnotesize
\setlength{\tabcolsep}{3pt}
\renewcommand{\arraystretch}{1.15}
\caption{\normalfont{Example problems. \kkk{}, \ddd{} and \rrr{} are the knowledge, problem-difficulty and reasoning labels.
The problem statement and hint are condensed from each problem's description and hint in the benchmark. ``Source'' gives where we obtain our reference parallel code.
}} 
\label{tab:examples}
\begin{tabularx}{\textwidth}{@{}>{\raggedright\arraybackslash}p{0.16\textwidth}
  >{\raggedright\arraybackslash}X
  >{\raggedright\arraybackslash}X
  >{\raggedright\arraybackslash}p{0.22\textwidth}@{}}
\toprule
Problem & Problem statement & Hint & Notes \\
\midrule
\textsf{\textbf{Merge}}\newline Merging\newline K1\,$\cdot$\,D1\,$\cdot$\,R:\,a\newline \textit{Sequence} & Given two arrays sorted in nondecreasing order, return one sorted array containing every element of both (duplicates kept). & Pick a pivot from the longer array, binary-search its rank in the other, and recursively merge the two resulting pairs of subranges in parallel, with a sequential cutoff for small merges. & \textit{Source:} ParlayLib~\cite{blelloch2020parlaylib}\newline Classic sequential and parallel algorithm. \\
\midrule
\textsf{\textbf{Parens}}\newline Balanced Parentheses\newline K1\,$\cdot$\,D1\,$\cdot$\,R:\,b\newline \textit{Sequence} & Given a sequence containing only \texttt{(} and \texttt{)}, determine whether the parentheses are correctly matched and nested. The empty sequence is balanced. & Map \texttt{(} to $+1$ and \texttt{)} to $-1$. The sequence is balanced exactly when every prefix sum is nonnegative and the total is zero. Compute the total and minimum prefix sum by an associative parallel reduction. & \textit{Source:} This work\newline Requires mapping parentheses to prefix sums. \\
\midrule
\textsf{\textbf{BFS}}\newline Breadth-First Search\newline K1\,$\cdot$\,D2\,$\cdot$\,R:\,a\newline \textit{Graph} & Given an unweighted, possibly directed graph in CSR format and a source vertex, return the shortest-path distance from the source to every vertex ($-1$ if unreachable). & Expand one frontier per level, processing outgoing edges in parallel; atomically claim unvisited vertices, pack discoveries into the next frontier, and split large adjacency lists to avoid high-degree bottlenecks. & \textit{Source:} PASGAL~\cite{dong2024pasgal}\newline Classic sequential and parallel algorithm. \\
\midrule
\textsf{\textbf{StuAge}}\newline Student Age (BFS Variant)\newline K2\,$\cdot$\,D1\,$\cdot$\,R:\,b\newline \textit{Graph} & Old sign-up sheets list student ids and the ages written in an unknown year; age differences within a sheet are correct. Student~0 is 60 now. Infer every student's current age, or $-1$ if it cannot be determined. & Link students on the same sheet by age-difference edges and run a parallel BFS from student~0, propagating ages. For long chains of sheets, use contraction-based connectivity that keeps each student's age offset to its representative. & \textit{Source:} Adapted from PASGAL~\cite{dong2024pasgal}\newline A variant of BFS. \\
\midrule
\textsf{\textbf{Shuffle}}\newline Knuth Shuffle\newline K2\,$\cdot$\,D1\,$\cdot$\,R:\,a\newline \textit{Sequence} & Given values and precomputed targets $s_i\in[0,i]$, return exactly the array produced by the sequential Knuth shuffle: for $i=n-1$ down to $0$, swap $A[i]$ and $A[s_i]$. & Deterministic reservations work when dependence chains are short. For an input-independent bound, express each final value through successor links that form disjoint paths, and resolve them by sorting and pointer jumping. & \textit{Source:} \cite{shun2015sequential,blelloch2020parlaylib}\newline Classic sequential and parallel algorithm. \\
\midrule
\textsf{\textbf{SubtreeSum}}\newline Subtree Total\newline K2\,$\cdot$\,D1\,$\cdot$\,R:\,b\newline \textit{Data structure} & Given a rooted tree (children in CSR format, possibly a long chain) with a nonnegative count at each node, return for every node the sum of the counts in its subtree. & Build an Euler tour with each node's count on its entry event; a subtree total is the difference of the prefix sums at the node's exit and entry, computed by a parallel list prefix sum. & \textit{Source:} Algorithm from \cite{tarjan1985efficient}, implemented by this work\newline Can be solved by Euler Tour Tree. \\
\midrule
\textsf{\textbf{StoneMerge}}\newline Stone Merging\newline K3\,$\cdot$\,D2\,$\cdot$\,R:\,b\newline \textit{DP} & $n$ piles of stones lie in a line. Repeatedly merge two adjacent piles, scoring the size of the new pile; return the minimum total score to merge all piles into one. & Process intervals in increasing length, evaluating all intervals of the same length in parallel, using prefix sums and Knuth's monotone split bounds. & \textit{Source:} Algorithm from \cite{ding2024parallel},\newline implemented by this work.\newline Equivalent to Optimal Alphabetical Tree. \\
\midrule
\textsf{\textbf{Josephus}}\newline Josephus Problem\newline K3\,$\cdot$\,D3\,$\cdot$\,R:\,a\newline \textit{Other} & $n$ monkeys stand in a circle and count off; every $k$-th one is eliminated. Return the number of the last remaining monkey. & Use the recurrence $J(1)=0$, $J(m{+}1)=(J(m)+k)\bmod(m{+}1)$; handle $k\le 2$ in closed form and jump ahead several steps when no wrap-around occurs. The recurrence is a sequential chain, so a single query has little parallelism. & \textit{Source:} This work\newline Classic sequential algorithm. No parallel solution known. \\
\bottomrule
\end{tabularx}
\end{table}

\myparagraph{Test Inputs and Reference Implementations.}
Each problem includes small correctness tests and 
two sets of performance inputs: Medium for sequential evaluation and Large for parallel evaluation.
The correctness tests cover edge cases such as empty inputs, duplicate values, 
and unreachable vertices. Outputs are validated against each problem's
requirements using exact comparisons, structural checks, numerical tolerances,
or approximation criteria as appropriate. Large inputs use deterministic
patterns or fixed random seeds, with sizes chosen separately for each problem.
For problems whose performance depends strongly on input structure or
distribution, we include multiple input families, such as regular and skewed
sparse-matrix rows or uniform and clustered point sets. %

\begin{figure}[tbp]
  \centering
  \includegraphics[width=\linewidth]{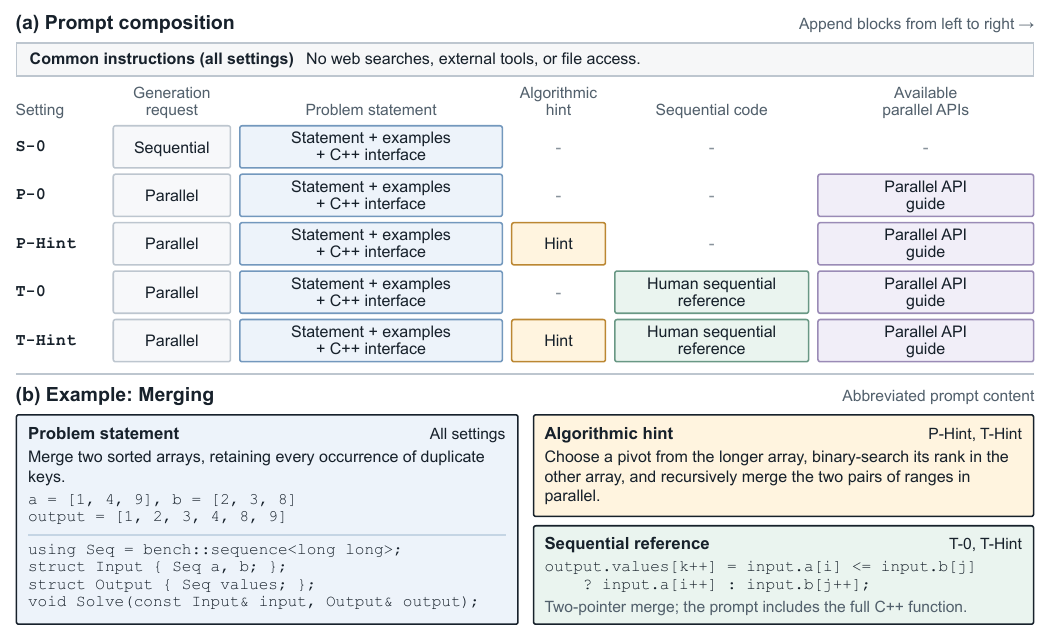}
  \caption{Prompt composition across the five generation settings.
  (a) Components are appended from left to right after the common instructions.
  (b) Abbreviated excerpts for Merging illustrate the shared problem statement,
  algorithmic hint, and sequential reference.}
  \label{fig:prompt-composition}
\end{figure}

For each problem, we provide sequential and parallel reference implementations
through a common interface. For sequential references, we implement efficient
standard algorithms, considering both asymptotic complexity and constant
factors. We favor simpler implementations when asymptotically faster
alternatives are substantially more complex. For example, our matrix
multiplication reference uses the conventional cubic-time algorithm with cache
blocking. 
The parallel references use implementations from libraries developed by
experts in parallel algorithms, such as GBBS~\cite{gbbs2021},
ParlayLib~\cite{blelloch2020parlaylib}, and PSI-Lib~\cite{men2026parallel},
as well as code released with research papers. 
Where existing code was
unavailable, human experts implemented the published algorithms.
One example is the Cartesian
tree reference, which implements the algorithm of Shun and
Blelloch~\cite{SB14cartesian}. 
The sequential reference provides a baseline for measuring speedup, while the parallel reference lets us assess
the performance of generated code relative to implementations by human experts.

\subsection{Code Generation}
\label{sec:code-generation}

\myparagraph{Generation settings.}
We evaluate five generation settings. In the sequential setting,
\texttt{S-0}, the model is asked to implement the problem sequentially.
For parallel generation, \pz{} asks the model to write parallel code
from the problem statement, examples, and C++ interface.
\phint{} adds an algorithmic hint, \tz{} adds the complete
human-written sequential reference, and \thint{} adds both. 
All four parallel settings provide the same parallel API guide. 

Figure~\ref{fig:prompt-composition} shows how prompts are assembled for all
five settings, with Merging as an example. In the \texttt{T} settings, the
sequential input comes from the maintained reference and is independent of
the model's \texttt{S-0} output. The model may change the algorithm or data
representation. The Merging example illustrates the difference between the
two forms of assistance: the reference uses a sequential two-pointer merge,
while the hint describes a recursive parallel decomposition.

\myparagraph{Generation protocol.}
All parallel settings provide ParlayLib-backed~\cite{blelloch2020parlaylib} fork--join operations and
primitives such as scan, reduce, and filter. Each program is generated in a
separate API call. The prompt requests a complete C++ implementation and
instructs the model not to search the web, call external tools, or access
files. Test generators, validators, and parallel reference code are excluded
from all prompts. We evaluate the generated program without repair or
selection among multiple candidates, and retain the prompt, response, source
code, and generation metadata.

\myparagraph{Models Evaluated.}
The main comparison includes five model configurations: Claude Haiku 4.5, Claude Opus 5,
Gemini 3.8 Flash, GPT-5.6 Luna, and GPT-5.6 Sol. For each model, we generate
one program per problem in each of the five settings, giving 250 sequential
and 1,000 parallel programs. All five models use the low reasoning-effort setting.
This setting follows each provider's definition and does not impose an equal
inference budget across models.

We also evaluated two ParEVO~\cite{yang2026parevo} models, DeepSeek-6.7B
and Qwen3-30B, which achieved pass rates of only 0\% and 10.4\%, respectively.
These low pass rates likely reflect their small model sizes and the
substantially greater difficulty of our tasks compared with prior benchmarks.
We therefore exclude these models from the subsequent results analysis.

\myparagraph{Token usage and cost.}
Table~\ref{tab:generation-cost} summarizes token usage across all 250 saved
generations per model, including programs that fail evaluation.
We estimate
API token charges using the providers' standard prices on October 1,
2026~\cite{openai2026pricing,anthropic2026pricing,google2026pricing}, accounting
for cache reads and writes separately.
\begin{table}[tbp]
\centering
\small
\setlength{\tabcolsep}{2.5pt}
\caption{\normalfont{Token usage (millions) and estimated API cost (USD) per model: 250 generations ($50$ problems $\times$ $5$ settings).}}
\label{tab:generation-cost}
\begin{tabular*}{\columnwidth}{@{\extracolsep{\fill}}lrrrrr@{}}
\toprule
\multirow{2}{*}{Model} & \multicolumn{2}{c}{Input} & \multirow{2}{*}{Output} & \multirow{2}{*}{Total} & \multirow{2}{*}{Cost (\$)} \\
\cmidrule(lr){2-3}
& Uncached & Cached & & & \\
\midrule
Claude Haiku 4.5 & 0.574 & 1.519 & 2.086 & 4.180 & 11.73 \\
Claude Opus 5 & 0.657 & 0.774 & 1.244 & 2.675 & 38.05 \\
Gemini 3.8 Flash & 3.501 & 0.049 & 0.769 & 4.318 & 5.51 \\
GPT-5.6 Luna & 0.715 & 1.942 & 0.307 & 2.964 & 0.55 \\
GPT-5.6 Sol & 0.897 & 2.141 & 0.464 & 3.502 & 13.72 \\
\midrule
Total & 6.344 & 6.425 & 4.869 & 17.638 & 69.56 \\
\bottomrule
\end{tabular*}
\end{table}

\subsection{Evaluation Methodology}
\label{sec:evaluation}

\myparagraph{Execution environment.}
Experiments run on a shared-memory machine with four Intel Xeon Gold
6252 processors, 96 physical cores, 192 hardware threads, and 1.5 TB of RAM.
Programs are compiled as C++20 with CMake Release builds. The evaluator sets
CPU affinity and the Parlay worker count for each run.

\myparagraph{Correctness checks.}
Each generated implementation is compiled with the shared evaluation harness.
The evaluator checks its output on the small correctness inputs and during
warmup on each performance input, using the validation rules described in
Section~\ref{sec:problem-suite}. Each call to the generated \texttt{Solve}
function has a 10-second wall-clock limit. Exceeding this limit stops evaluation
of that program for the problem; reference execution and input preparation
are outside the limit. We distinguish compilation errors (CE), incorrect
outputs (WA), timeouts (TLE), and other execution failures (RE). A program
passes only if it completes all required checks and executions within the
limit.

\myparagraph{Timing protocol.}
Sequential programs use one worker on Medium inputs; parallel programs use
192 workers on Large inputs, also evaluated by the one-worker sequential
reference. For each input, parallel runs include one validated warmup and
three timed executions; one-worker runs time the warmup only. We time only
\texttt{Solve}, including internal initialization and allocation, and exclude
input generation, output reservation, reference computation, and validation.
We first average the execution times for each input, then take the geometric
mean of these averages across inputs.

\myparagraph{Performance metrics.}
We report the pass rate and average speedup over both the sequential and
human parallel references. For each parallel setting, both speedup averages
include all 50 problems. Let $t^{\mathrm{seq}}_p$ and $t^{\mathrm{par}}_p$ be
the reference runtimes for problem $p$ on the Large inputs. For model $m$ and
setting $c$, the runtime used for scoring, $\hat{t}_{m,c,p}$, is the
program's runtime if it passes and $t^{\mathrm{seq}}_p$ if it fails. 
This is to ensure a fair comparison when averaging a model's performance over all problems, 
as simply excluding failed runs may make a model with a low pass rate appear to perform well. 
To prevent this, we adopt a practical assumption: any failed parallel program can always fall back to sequential execution, 
and we uniformly assign our reference sequential runtime to all such failures. 
Note that this affects only the speedup calculation; the
program still counts as a failure in the pass rate. Passing runtimes are
used as measured, including those slower than the sequential reference. 
Thus, we compute the speedup over sequential and parallel reference code as:

\begin{equation}
S^{\mathrm{seq}}_{m,c,p}=\frac{t^{\mathrm{seq}}_p}{\hat{t}_{m,c,p}},
\qquad
S^{\mathrm{par}}_{m,c,p}=\frac{t^{\mathrm{par}}_p}{\hat{t}_{m,c,p}}.
\end{equation}

\begin{figure}[tbp]
  \centering
  \subfloat[Speedup over the human-written sequential code.\label{fig:heatmap-seq}]{%
    \includegraphics[width=\textwidth]{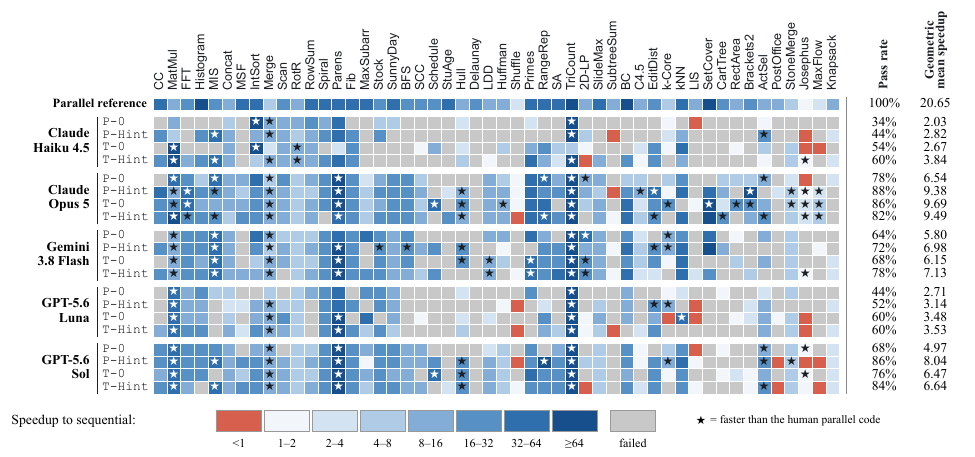}}
  \par
  \subfloat[Speedup over the human-written parallel code.\label{fig:heatmap-parallel}]{%
    \includegraphics[width=\textwidth]{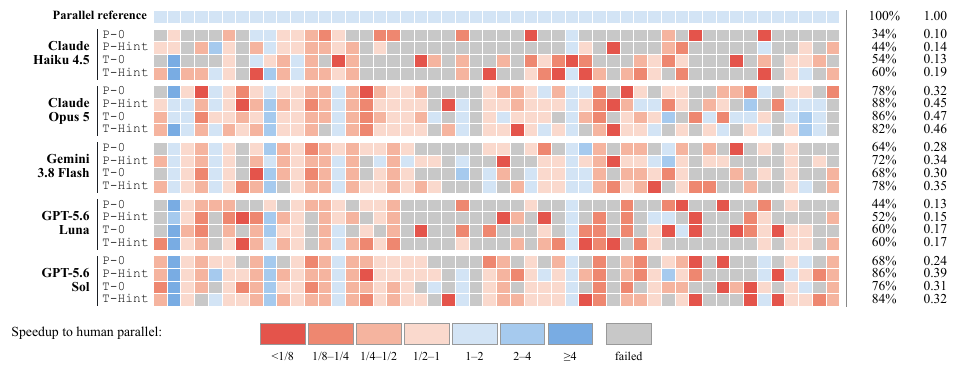}}
  \caption{Parallel-code performance on 50 problems with 192 workers.
  Both panels share the column labels above (a); the top row is the human parallel reference.
  Each model has four rows: \pz{}, \phint{}, \tz{}, and \thint{}.
  Blue denotes speedup of at least $1\times$ over the panel's baseline, red denotes slowdown, and gray denotes failure.
  Stars in (a) mark generated code faster than the human parallel reference.
  The rightmost columns give pass rates and geometric-mean speedups over all 50 problems, substituting sequential reference runtimes for failures.}
  \label{fig:overall-speedup}
\end{figure}

For each model and setting, the average speedup is the geometric mean
across all 50 problems:
\begin{equation}
G^b_{m,c}=\left(\prod_{p=1}^{50}S^b_{m,c,p}\right)^{1/50},
\quad b\in\{\mathrm{seq},\mathrm{par}\}.
\end{equation}
These are the ``Geometric mean speedup'' columns in
Figures~\ref{fig:heatmap-seq} and~\ref{fig:heatmap-parallel}, respectively.
Higher indicates better performance. 
A speedup above one indicates faster execution than the
corresponding reference. Speedups may come from better algorithms or
implementations, not just parallelism.

\section{Results and Analysis}
\label{sec:results}

We organize the results around two questions: whether a generated answer
works, and how much speedup it provides. Compilation failures, wrong
answers, timeouts, and runtime errors all count as failures.
We report pass rate and geometric-mean speedup over all 50 problems, using
the sequential reference runtime for failed tests as defined in
Sec.~\ref{sec:evaluation}. 
Supplementary analyses examine runtime ratios over passing programs. 
We also examine how results vary across problem categories
and with the assistance provided in the prompt.
For categories, we use \kkk{} to denote knowledge (1-3), \ddd{} for difficulty (1-3),
and \rrr{} for reasoning (a/b). For both \kkk{} and \ddd{}, 1 means easiest; 3 means hardest. 
Generation settings are denoted as \pz{}, \phint{}, \tz{}, \thint{}, as
introduced in Section~\ref{sec:code-generation}.

\subsection{Pass Rates and Failure Modes}

\begin{table}[tbp]
\centering
\small
\setlength{\tabcolsep}{3pt}
\renewcommand{\arraystretch}{1.08}
\caption{\normalfont{Pass rates and failure modes for sequential generation
(\texttt{S-0}) and direct parallel generation (\pz{}). Per-model percentages are over
the 50 problems; ``passed'' is the pass rate. CE: compilation error;
WA: wrong answer; TLE: time limit exceeded; RE: runtime error.}}
\label{tab:generation-pass-rates}
\setlength{\tabcolsep}{6pt}
\begin{tabular}{>{\bfseries}lc|*{5}{r}}
\toprule
Model & Setting & \textbf{passed} & CE & WA & TLE & RE \\
\midrule
\multirow{2}{*}{\shortstack[l]{Claude\\Haiku 4.5}}
& \texttt{S-0} & \textbf{68\%} & 2\% & 6\%  & 20\% & 4\% \\
& \pz{} & \textbf{34\%} & 8\% & 14\% & 38\% & 6\% \\
\addlinespace[3pt]
\multirow{2}{*}{\shortstack[l]{Claude\\Opus 5}}
& \texttt{S-0} & \textbf{88\%} & 0\% & 12\% & 0\%  & 0\% \\
& \pz{} & \textbf{78\%} & 0\% & 8\%  & 14\% & 0\% \\
\addlinespace[3pt]
\multirow{2}{*}{\shortstack[l]{Gemini\\3.8 Flash}}
& \texttt{S-0} & \textbf{90\%} & 0\% & 8\%  & 0\%  & 2\% \\
& \pz{} & \textbf{64\%} & 6\% & 14\% & 16\% & 0\% \\
\addlinespace[3pt]
\multirow{2}{*}{\shortstack[l]{GPT-5.6\\Luna}}
& \texttt{S-0} & \textbf{78\%} & 0\% & 14\% & 6\%  & 2\% \\
& \pz{} & \textbf{44\%} & 0\% & 24\% & 30\% & 2\% \\
\addlinespace[3pt]
\multirow{2}{*}{\shortstack[l]{GPT-5.6\\Sol}}
& \texttt{S-0} & \textbf{98\%} & 0\% & 0\% & 0\%  & 2\% \\
& \pz{} & \textbf{68\%} & 2\% & 8\% & 22\% & 0\% \\
\bottomrule
\end{tabular}
\end{table}

In general, models are less successful at generating parallel solutions than
sequential ones under our evaluation protocol.
Table~\ref{tab:generation-pass-rates} shows that all five models have lower
pass rates in \pz{} than in \texttt{S-0}. Even GPT-5.6 Sol, which passes
49 of the 50 tasks sequentially (98\%), passes only 34 in \pz{} (68\%).
This gap suggests that the ability to solve a problem sequentially does
not readily carry over to producing parallel code that meets either
correctness or runtime requirements.

Wrong answers and timeouts account for most failures in direct parallel
generation. Of the 106 failures in \pz{}, 34 are WA and 60 are TLE,
together accounting for 88.7\% of failures;
only eight are CE and four are RE. WA may reflect data races or
synchronization errors, while TLE may reflect inefficient use of the
available parallelism. These outcomes indicate that the main challenge
lies in producing programs that compute the required result within the
execution budget.

\subsection{Speedup over Sequential and Parallel References}

Generated parallel code often provides substantial speedup over the
sequential reference. Across the five models and four parallel settings,
644 of the 1,000 generated programs outperform that reference on the Large
inputs, and 597 (59.7\%) exceed 2$\times$ speedup
(Figure~\ref{fig:heatmap-seq}). The programs exceeding 2$\times$ cover
47 of the 50 problems, showing that useful acceleration extends across
most of the benchmark suite.

The magnitude of speedup over sequential code depends on the parallelism
available in each problem and on the size and structure of the test inputs.
The human parallel reference, shown in the top row of
Figure~\ref{fig:heatmap-seq}, illustrates this variation: its speedup ranges
from 1.003$\times$ for Josephus to 88.07$\times$ for Set Cover, with a
geometric mean of 20.65$\times$ and 42 problems exceeding 10$\times$.
Most benchmark tasks therefore offer substantial opportunities for
acceleration, but the scale of these opportunities varies widely. The
human parallel reference provides the context needed to assess how much
of this speedup generated code achieves on each workload.

Despite these gains over sequential code, generated programs rarely
outperform the human parallel reference. Figure~\ref{fig:heatmap-parallel}
shows that only 145 programs do so: 14.5\% of all attempts, or 21.7\% of
the 669 passing programs. Individual gains reach 2.55$\times$ for Merging
and 6.43$\times$ for Dense Matrix Multiplication, showing that the provided
parallel references admit further optimization. These successes remain
uncommon, however, even among programs that pass the evaluation.

The average speedups likewise reveal a substantial performance gap to
human-written parallel code. Across the 20 model--setting combinations,
geometric-mean speedups over the sequential reference range from
2.03$\times$ to 9.69$\times$, whereas
those over the parallel reference range from 0.098$\times$ to 0.469$\times$.
Both use all 50 problems and the sequential fallback rule in
Section~\ref{sec:evaluation}. 
Even the model with the highest average speedup (Claude Opus 5 in \tz{}) takes 2.13 times as long as the human
parallel reference under this scoring rule despite its 9.69$\times$ gain over sequential code. 
Thus, even the strongest average result leaves
substantial room for improvement relative to human parallel implementations.

These results motivate comparing generated code with both sequential and
human parallel references. Prior evaluations report speedup over sequential
code, as in ParEVO's ParEval experiments~\cite{yang2026parevo}, or count programs exceeding a
speedup threshold over sequential code, as in PCEBench's \texttt{SpeedPass@k}
(e.g., 1.5$\times$)~\cite{chen2025pcebench}.
\ourbench{} also normalizes this speedup by the human parallel reference's
speedup on the same problem and inputs. The resulting ratio is exactly the
speedup over the parallel reference. This comparison helps account for differences in
available parallelism and test inputs across problems. Together, the two
references show both whether generated code provides useful acceleration
and how closely it matches the performance achieved by human parallel code.

\begin{figure}[tbp]
  \centering
  \includegraphics[width=\linewidth,height=0.72\textheight,keepaspectratio]{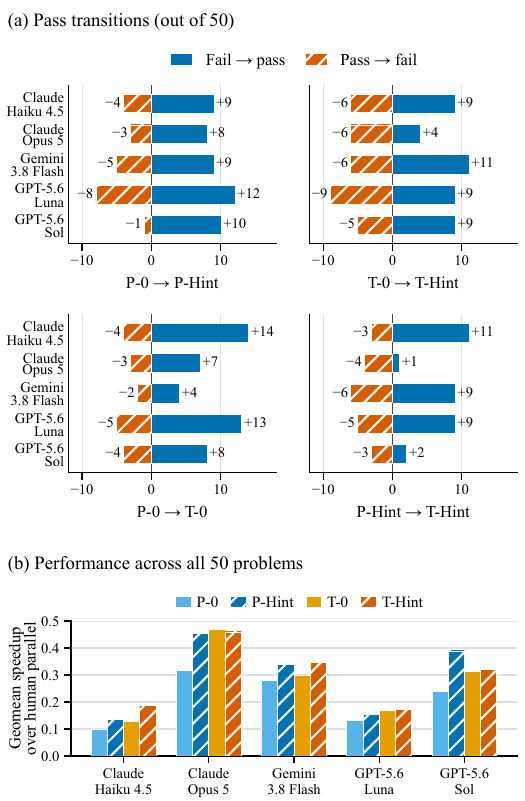}
  \caption{Effects of algorithmic hints and sequential source code.
  (a) Tasks changing from fail to pass (positive) or pass to fail (negative),
  out of 50 per model. The top row adds hints; the bottom row adds sequential
  code. Model labels are shared within each row.
  (b) Geometric-mean speedup over the human parallel reference across all
  50 problems, with failures assigned the sequential reference runtime.
  Higher scores are better.}
  \label{fig:hint-effects}
\end{figure}

\subsection{Effects of Algorithmic Hints and Sequential Code}

Figure~\ref{fig:hint-effects} compares the effects of algorithmic hints
and sequential source code, separately and in combination. Performance
scores measure geometric-mean speedup over the human parallel reference
across all 50 problems per model, using the sequential reference runtime
for failed programs (Section~\ref{sec:evaluation}). Overall scores pool
all 250 model--problem results per setting with equal weight.
This score therefore reflects both whether generated programs pass and
how fast they run.

Algorithmic hints improve direct generation.
From \pz{} to \phint{}, the overall pass rate rises from
57.6\% to 68.4\%, and the overall performance score improves by 35.2\%.
All five models pass more tasks and achieve higher performance scores,
with performance gains ranging from 16.1\% to 61.6\%.
These net gains include both improvements and regressions: 48 failures
become successes, while 21 successes become failures
(Figure~\ref{fig:hint-effects}(a), top left).

Sequential reference code also improves generation without hints.
From \pz{} to \tz{}, the overall pass rate increases from
57.6\% to 68.8\%, and the overall performance score improves by 28.3\%.
As with hints alone, both metrics improve for all five models.
Comparing the two forms of assistance, sequential code yields a slightly
higher pass rate than hints alone, but a lower performance score.

The benefits of hints are smaller when sequential code is already
provided. From \tz{} to \thint{}, the overall pass rate
increases from 68.8\% to 72.8\%, and the overall performance score improves
by 11.2\%. This net gain of ten passing programs includes 42 failures
becoming successes and 32 successes becoming failures
(Figure~\ref{fig:hint-effects}(a), top right). Benefits also vary by model:
Claude Opus 5 passes two fewer tasks and its performance score decreases
by 2.1\%.

Similarly, adding sequential code when hints are already provided
raises the overall pass rate from 68.4\% in \phint{} to 72.8\% in
\thint{}, while improving the overall performance score by only
5.5\%. Although \thint{} achieves the highest overall pass rate and
performance score (0.277), combining the two forms of assistance does not
produce the best results for every model: GPT-5.6 Sol's score decreases
by 17.3\% from \phint{} to \thint{}.

\subsection{Performance across Problem Categories}

\begin{table}[tbp]
\centering
\caption{\normalfont \pz{} results by category, pooled across five models.
$n$: problems; $G_s$, $G_p$: geometric-mean speedups over human
sequential and parallel references. Failures use sequential runtime.}
\label{tab:category-results}
\small
\setlength{\tabcolsep}{2.5pt}
\begin{tabular}{@{}lrrrrrrrr@{}}
\toprule
 & K1 & K2 & K3 & D1 & D2 & D3 & Ra & Rb \\
\cmidrule(lr){2-4}\cmidrule(lr){5-7}\cmidrule(lr){8-9}
$n$ & 21 & 20 & 9 & 34 & 13 & 3 & 36 & 14 \\
Pass (\%) & 74.3 & 47.0 & 42.2 & 62.9 & 50.8 & 26.7 & 61.7 & 47.1 \\
$G_s$ & 7.78 & 2.97 & 1.66 & 5.33 & 2.54 & 1.14 & 4.27 & 3.40 \\
$G_p$ & 0.283 & 0.128 & 0.205 & 0.213 & 0.131 & 0.372 & 0.229 & 0.127 \\
\bottomrule
\end{tabular}
\end{table}

Performance drops sharply beyond course-level problems
(Table~\ref{tab:category-results}). In \pz{}, the pooled pass rate
is 74.3\% for K1, versus 47.0\% for K2 and 42.2\% for K3.
The useful form of assistance also differs: for K3, providing sequential
code raises the pass rate by 22.2 percentage points
(\pz{} to \tz{}), compared with only 4.4 points from hints
(\pz{} to \phint{}). A concrete sequential implementation
thus provides more help than algorithmic guidance alone on these tasks.

Even when efficient parallel algorithms are known, models leave much of
their speedup unrealized. On D1, \pz{} achieves a geometric-mean
speedup of 5.33$\times$ over sequential code, compared with 25.05$\times$
for the human parallel reference. D3's higher $G_p$ reflects a smaller
reference gain (3.05$\times$); generated code achieves only 1.14$\times$
over sequential code.

Providing both forms of assistance does not close the gap for tasks
requiring additional reasoning. The Ra--Rb pass-rate gap is 14.5 percentage
points in \pz{} and remains 13.8 points in \thint{}.
In the latter setting, Rb's $G_p$ is 0.169, roughly half Ra's 0.335.

The gap associated with additional reasoning varies with both
knowledge availability and parallel difficulty. In \pz{}, pooling
all five models, the Ra--Rb pass-rate gap is only 1.3 percentage
points within K1, compared with 33.8 within K2 and 13.0 within K3.
The gap is also larger within D2 than D1: 37.2 versus 9.8 points.
The larger gaps for K2 than K1, and for D2 than D1, persist across
all four parallel settings. K3 is less consistent: in \tz{},
Rb achieves a higher pass rate than Ra (70\% versus 60\%).
These comparisons are descriptive: the categories overlap,
K2, K3, and D2 each contain only four Rb problems, and D3
contains no Rb problems.

\subsection{Case Studies}

Using parallel primitives can still incur substantial avoidable work and
memory traffic. For Balanced Parentheses, Claude Haiku 4.5's \tz{}
program passes but takes 23.39 times as long as the human parallel reference.
It materializes two input-sized 64-bit integer sequences to compute and
check every prefix sum. The reference reduces summaries containing only a
total sum and minimum prefix sum, avoiding these intermediate arrays.
This identifies unnecessary storage and computation in the generated code,
although the timings do not isolate their individual costs.

In cases where models outperform human baselines, the tasks are predominantly well-studied problems with rich open literature. 
For instance, in Dense Matrix Multiplication (MatMul), Claude Opus 5's \thint{} implementation achieves 6.43$\times$ \emph{speedup} over the human reference. 
Notably, the model applies 2D output tiling: it assigns disjoint output tiles to parallel tasks, 
accumulates each tile locally, and accesses rows of the second matrix contiguously. 
This is a common optimization to improve locality. 
The human reference uses a more straightforward computation, which computes output entries independently,
traversing a column of the second matrix for each entry. 
This case highlights optimization opportunities beyond parallelism, where algorithmic knowledge is more widely documented and readily exploited by models.

Another interesting finding arises from comparing structurally similar
problems with different reasoning requirements. Across five models
and four parallel settings (20 programs per problem),
prefix sum (\texttt{Scan}) and its scan-based variants
\texttt{Stock}, \texttt{Fib}, and \texttt{Parens} achieve pass
rates of 85\%, 85\%, 85\%, and 100\%, respectively.
In contrast, breadth-first search (\texttt{BFS}) achieves 60\%,
versus 15\% and 30\% for its application-based variants
\texttt{StuAge} and \texttt{Schedule}, which require deriving
a graph formulation. These examples suggest that additional
reasoning is more challenging for the BFS variants than for
the scan-based variants.

\subsection{Limitations and Implications}

We acknowledge several potential limitations of our current evaluation setup to ensure a more objective and balanced interpretation of our findings. 
First, we evaluate one program per model, problem, and setting, which primarily reflects single-sample performance rather than generation variability. 
Similarly, adopting low reasoning effort serves as an operational baseline; exact inference budgets naturally vary across proprietary providers. 
Our performance tests focus on scaling with high parallelism (192 threads), leaving cases with limited parallelism unexplored. 
Finally, the current problem set is kept relatively small to ensure reference code quality and comprehensive test input design. 
Finer-grained statistical observations should naturally be interpreted with awareness of the modest sample size. 
We leave broader exploration as future work, including diverse model configurations (e.g., varying reasoning budgets and multi-round iterations), 
alternative hardware environments, and an expanded problem suite. 
In addition to our own continued efforts, 
we will open-source our benchmark and welcome external contributions to further enrich the suite.

Our speedup metric assigns the sequential reference runtime to failed
programs. In practice, detecting a failure and switching to sequential code
would take additional time, which our metric does not include. We therefore
report pass rates alongside speedups to show how often generated programs
succeed without this fallback. 

\section{Related Work}
\label{sec:related}

This section reviews prior work on evaluating LLM-generated code, with a focus on parallel code.

\subsection{Parallel Code Benchmarks}
\myparagraph{PCEBench~\cite{chen2025pcebench}} contains 621 prompts for generating OpenMP and MPI code, most of them derived by LLM agents from LeetCode problems, and scores generated code on compilation, execution, data-race freedom, correctness, and speedup.
While PCEBench represents an early effort to evaluate models on generating non-trivial parallel algorithms, our benchmark differs in several key aspects. 
PCEBench only measures whether the code exceeds a speedup threshold over a sequential implementation (e.g., 1.5$\times$). 
Such a criterion is a low bar for parallel algorithms: in our experiments, 644 of the 669 passing programs are faster than the sequential reference, but only 145 are faster than the parallel human-based reference. 
They also include 428 LeetCode-style problems and test whether a correct solution can be written within a time limit. 
In contrast, \ourbench{} adopts a small problem set to ensure most of them exhibit non-trivial parallelism to explore, 
and categorizes them based on the difficulty, knowledge availability and reasoning requirement, allowing for more fine-grained understanding of the models' behavior.
This also allows us to provide high-quality human parallel reference code as a more realistic baseline. 
Consequently, \ourbench{} compares the quality of the code from different models with a clearer view of how close they approach a viable and well-optimized parallel solution. 
While a direct comparison with PCEBench would be useful, we were unable to find a public repository from them and therefore omitted an empirical comparison with it. 

\myparagraph{ParEval~\cite{nichols2024can}} is an open-source and widely used benchmark, and one of the earliest for LLM-generated parallel code.
Its problems are short standalone functions for basic computations such as scan, sort, reduction, and stencil updates. 
This level of difficulty was appropriate in 2024: the best model evaluated in the paper has a one-round pass rate below 40\% on the parallel prompts. 
Accordingly, ParEval mainly measures %
the correctness and speedup over sequential code of the model-generated code.
LLMs have improved considerably since then. 
In Fig.~\ref{fig:overall-speedup}, current models solve most of the problems of this kind in \ourbench{} and obtain substantial speedups over the sequential code.
This progress motivates a benchmark with harder problems, which require designing parallel algorithms, and with a stronger baseline, namely expert-written parallel code.

\myparagraph{Other evaluations.} Several later studies follow a similar approach with ParEval~\cite{nichols2024can} in other settings.
Yasna et~al.~\cite{yasna2026evaluating} extend ParEval to the task-based HPX runtime, and ParBench~\cite{jhaveri2026parbench} evaluates translation between parallel APIs without measuring performance.
Three smaller studies ask LLMs to add OpenMP to the loop nests of PolyBench~\cite{yadav2025evaluating}, to write one embarrassingly parallel program in several C++ paradigms~\cite{diehl2026llm}, and to parallelize textbook algorithms~\cite{cheng2026cross}. 
In these studies, the task is mainly to speed up a given algorithm, and performance is compared mainly with sequential code or with the input program. 
The focus of \ourbench{} is different: it tests the design and implementation of parallel algorithms, by checking only the output of a solution so
a model is free to choose its algorithm, and by comparing every program with human-written parallel code.

\subsection{Parallel Code Generation}

\myparagraph{ParEVO~\cite{yang2026parevo}} is a system for generating parallel code in ParlayLib~\cite{blelloch2020parlaylib} and Rust, consisting of a synthetic fine-tuning corpus, models fine-tuned on it, and an evolutionary agent that iteratively refines a program using feedback from compilers, race detectors, and measured running time. 
ParEVO shares two design choices with \ourbench{}: it targets ParlayLib, and on several problems it compares generated code against expert-written parallel implementations from PBBS~\cite{shun2012brief} and its Rust port.
The goals, however, are different. 
ParEVO is a method for producing better parallel code, through fine-tuning and iterative search, whereas \ourbench{} is a benchmark that measures the code that models produce from a problem statement across problems with different algorithmic demands. The two are complementary. 
As noted in Section~\ref{sec:code-generation}, we evaluated their models, which achieved a low pass rate (possibly due to small model sizes compared to other models we tested), so we exclude them from the main experiments. 

\myparagraph{Other generation systems.} Other systems improve parallel code generation either by training the model or by adding a search procedure around it.
ParCoder~\cite{chen2026parcoder} pretrains and fine-tunes a small model for generating OpenMP and MPI code.
Huang et~al.~\cite{huang2025paracoder} build an agent that rewrites sequential C++ into OpenMP using retrieved examples and compiler feedback.
Singh et~al.~\cite{singh2025can} generate several candidates at inference time and select among them, and find that selecting by executing the code is more reliable than selecting with an LLM.
When these systems report performance, the baseline is the sequential code or the original program. 
Our experiments use a single generation per problem, and therefore measure what a model produces on its own. 
The benchmark itself does not depend on this choice or on a particular parallel framework, since a solution only has to implement the given C++ interface, so \ourbench{} can also be used to evaluate such systems, with expert-written parallel code as the baseline. 

\section{Conclusion}

We presented \ourbench{}, a benchmark of 50 problems for evaluating 
parallel algorithm design and implementation by large language models.
It combines correctness tests and performance workloads with sequential
and parallel reference implementations written by human experts. 
To unlock fine-grained analysis on model performance, 
we categorize the problems based on their inherent difficulty, 
knowledge availability, and reasoning depth, and also
test settings with different levels of developer assistance (hints and/or sequential code). 

Across five models and four parallel settings, 669 of 1,000 programs pass
the evaluation. Of these, 644 outperform the sequential reference, but only
145 outperform the parallel reference. Algorithmic hints and sequential
code improve overall pass rates and performance, although some previously
solved tasks fail with this additional assistance. 
Well-solved tasks are typically those with widely available documentation, whereas lesser-known problems pose significantly greater challenges for current models.
We will continue expanding the benchmark in the future regarding more problems, diverse model configurations, and various hardware platforms.

\clearpage
\bibliographystyle{unsrtnat}
\bibliography{bib/strings,bib/main,local}

\end{document}